\documentclass[aps,prl,twocolumn,superscriptaddress,notitlepage]{revtex4-2}

\usepackage{amsmath,amssymb,bm}
\usepackage{graphicx}
\usepackage{booktabs}
\usepackage{physics}           % delete if unused
\usepackage[toc]{appendix}
\usepackage{enumitem}
\usepackage[normalem]{ulem}
\usepackage[dvipsnames,usenames]{xcolor}
\definecolor{Green}{HTML}{1B9E77}
\definecolor{Blue}{HTML}{377EB8}
\definecolor{Red}{HTML}{E41A1C}
\definecolor{Purple}{HTML}{984EA3}

\newcommand{\PRLsection}[1]{%
  \par\vspace{1mm}%
  \noindent\textcolor{blue}{\textit{#1.—}}\ %
}

\usepackage{bm}

\newcommand{\bR}{\mathbf{R}}
\usepackage[
  colorlinks=true,
  linkcolor=blue,
  citecolor=blue,
  urlcolor=blue,
  breaklinks=true,
  bookmarks=true
]{hyperref}

\begin{document}
%\title{Phononic RKKY Spin Interaction from Angular-Momentum Fluctuations}
\title{Long-Range Spin Exchange Mediated by Phonon Vacuum Fluctuations}
\author{Pablo Reiser} 
\email{pcir20@bath.ac.uk}
\affiliation{Department of Physics, University of Bath, Claverton Down, Bath BA2 7AY, United Kingdom}

\author{Habib Rostami}
\email{hr745@bath.ac.uk}
\affiliation{Department of Physics, University of Bath, Claverton Down, Bath BA2 7AY, United Kingdom}

\begin{abstract}
Can localized spins interact over long distances in the absence 
of itinerant electrons? We show that vacuum fluctuations of 
phonon angular momentum mediate long-range Ising exchange in 
two-dimensional insulators, even when individual phonon modes 
carry no mean angular momentum. Virtual acoustic phonon pairs 
generate a nonanalytic $|\mathbf{k}|$ contribution to the angular-momentum 
susceptibility, giving rise to a universal, isotropic, 
nonoscillatory $R^{-3}$ interaction.
On a hexagonal lattice, the exchange sign depends on the impurity 
sublattices and spin--phonon couplings. The interaction exhibits 
thermal scaling and vanishes between distinct sites in the classical 
limit, establishing an intrinsically quantum phononic counterpart 
of the electronic RKKY interaction.
\end{abstract}
\maketitle
\date{\today}

\PRLsection{Introduction}
Electron-mediated exchange between localized spins underlies
magnetic ordering and enables control of spin correlations through
the host electronic structure. In metals, its paradigmatic form
is the Ruderman--Kittel--Kasuya--Yosida (RKKY) interaction
\cite{Ruderman1954,Kasuya1956,Yosida1957}.
Local $s$--$d$ exchange,
$H_{s\text{-}d}=J_{sd}\sum_i\mathbf{S}_i\cdot\mathbf{s}_e(\bR_i)$,
generates, to second order in $J_{sd}$, the Heisenberg coupling
$H_{\mathrm{RKKY}}=J(\bR)\mathbf{S}_1\cdot\mathbf{S}_2$
for a spin-rotation-invariant host, where $\bR=\bR_1-\bR_2$.
The coupling is governed by the static electronic spin
susceptibility and thus reflects the host band structure and
carrier density
\cite{Aristov1997,Saremi2007,Black-Schaffer2010,Kogan2011}.
For an isotropic electron gas at zero temperature, the asymptotic
envelope decays as $R^{-3}$ in three dimensions and $R^{-2}$ in
two dimensions, with $2k_F$ oscillations analogous to Friedel
oscillations \cite{Aristov1997}.
In graphene, the Dirac spectrum instead yields an $R^{-3}$ decay
at charge neutrality, while finite doping restores the oscillatory
$R^{-2}$ asymptote
\cite{Saremi2007,Black-Schaffer2010,Kogan2011}.
In doped monolayer transition-metal dichalcogenides, the $R^{-2}$
envelope persists, while spin--orbit coupling and valley structure
enrich the interaction with Ising, $S^z_{1}S^z_{2}$, and
Dzyaloshinskii--Moriya,
$[\mathbf{S}_1\times\mathbf{S}_2]^z$,
terms beside the Heisenberg component \cite{Parhizgar2013}. In flat bands, quantum geometry can govern RKKY exchange \cite{oh2026quantumgeometryrkkyflat}.

However, when the chemical potential lies within the band gap,
the electron-mediated indirect exchange becomes exponentially
short-ranged. For a two-dimensional gapped Dirac model with the chemical
potential inside the gap, the large-distance envelope behaves as
\mbox{$|J(R)|\propto R^{-3/2}e^{-R/R_0}$}, where
$R_0=\hbar v_F/\Delta$, $v_F$ is the Dirac velocity, and
$\Delta$ denotes the full band gap
\cite{Dugaev2006,Kogan2013}.   
The exponential suppression of electron-mediated exchange in
insulators motivates a natural question: can phonons mediate
long-range interactions between localized spins in an electronic
insulator? 

\begin{figure}[t]
    \centering
    \includegraphics[width=\columnwidth]{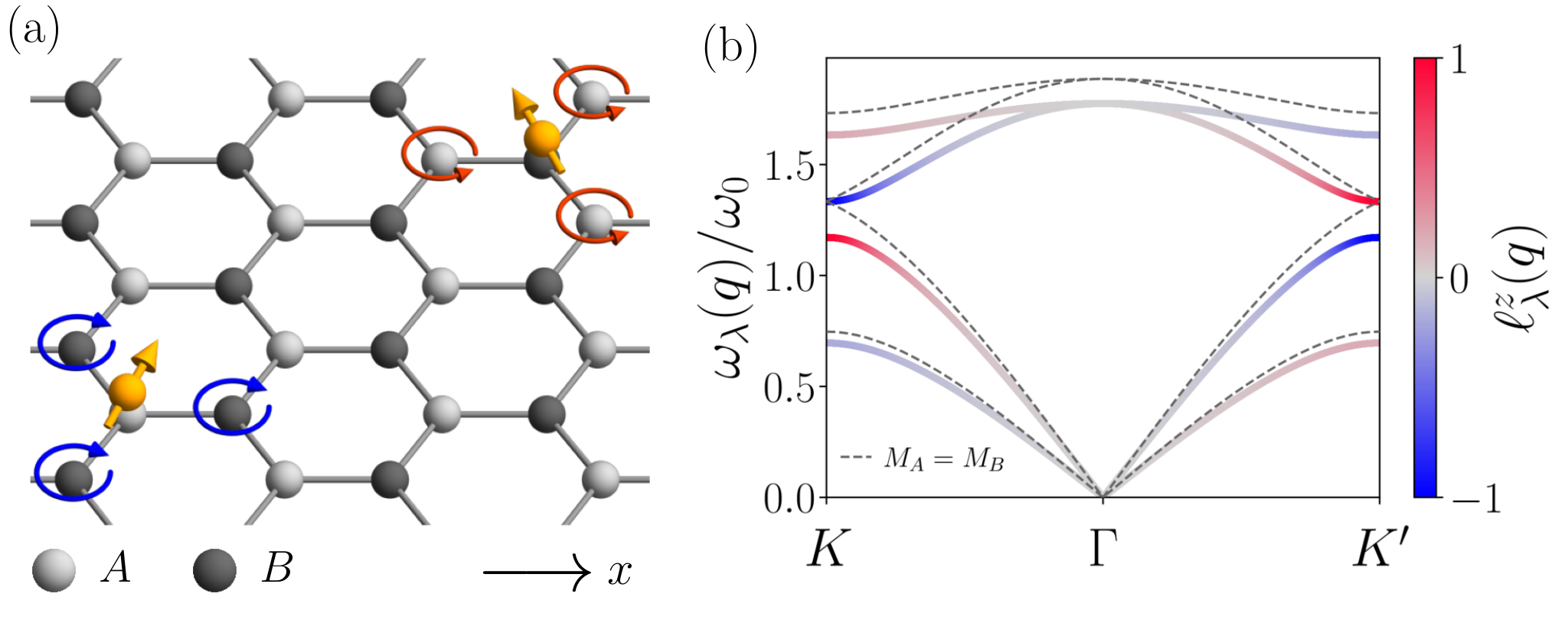}
\caption{
(a) Hexagonal lattice with sublattices $A$ (light gray) and
$B$ (dark gray), hosting magnetic impurities (orange).
Circular arrows indicate local phonon angular momentum,
and $x$ follows the armchair direction.
(b) Phonon dispersions along $K$--$\Gamma$--$K'$,
colored by the projected angular momentum
$\ell^z_\lambda(\mathbf{q})=\sum_{\alpha}\ell^z_{\alpha,\lambda}(\mathbf{q})$.
Solid (dashed) curves represent unequal (equal) sublattice
masses, with frequencies normalized by
$\omega_0=\sqrt{2\mathcal{C}_r/(M_A+M_B)}$.
Parameters are $(M_A,M_B)=(10.8,14)\,\mathrm{u}$ and
$(\mathcal{C}_r,\mathcal{C}_t)
=(47.91,8.91)\,\mathrm{eV/\AA^2}$,
with force constants calibrated to the acoustic velocities
of Ref.~\cite{Dong2024Interface}.
The equal-mass case uses the average mass. 
}         
\if0
\caption{
(a) Hexagonal lattice with sublattices $A$ (light gray)
and $B$ (dark gray), hosting two magnetic impurities
with spins $\mathbf{S}_1$ and $\mathbf{S}_2$ (orange).
Red and blue circular arrows indicate the sense of
the local phonon angular momentum coupled to each spin.
The $x$ axis follows the armchair direction.
(b) Acoustic and optical phonon dispersions along
$K$--$\Gamma$--$K'$.
Color encodes the sign and magnitude of the projected
phonon angular momentum $\ell^z_\lambda(\mathbf{q})$.
Solid curves correspond to unequal sublattice masses;
dashed curves show the equal-mass reference.
Frequencies are expressed in units of
$\omega_0=\sqrt{2\mathcal{C}_r/(M_A+M_B)}$.
The unequal-mass parameters are
$(M_A,M_B)=(10.8,14)\,\mathrm{u}$ and
$(\mathcal{C}_r,\mathcal{C}_t)
=(47.91, \, 8.91)\,\mathrm{eV/\AA^2}$. We calibrate the effective force constants
$\mathcal{C}_r$ and $\mathcal{C}_t$ by matching the
reference long-wavelength in-plane acoustic
velocities in Ref.~\cite{Dong2024Interface}. The equal-mass parameters are defined using the average mass of hBN, while keeping the force constants unchanged.
}
\fi
    \label{fig:1}
\end{figure}

In this Letter, we investigate a phononic analogue of the RKKY
interaction in an electronic insulator. Phonons carrying orbital
angular momentum (OAM), $\mathbf{L}_{\mathrm{ph}}$, often termed
axial or chiral phonons
\cite{Juraschek2025,Zhang2015,Zhang2026,Zhu2018,Zhang2014},
couple to localized spins through
\mbox{$H_{\rm s\text{-}ph}=\hbar^{-2}\sum_i g_i\mathbf{S}_i
\cdot\mathbf{L}_{\mathrm{ph}}(\bR_i)$},
as illustrated in Fig.~\ref{fig:1}(a).
This coupling is analogous to $s$--$d$ exchange,
with local phonon angular momentum replacing the
conduction-electron spin density, and is closely related
to the spin--Raman interaction underlying phonon Hall
and rotoelectric effects
\cite{Sheng2006,Kagan2008,Hamada2020Rotoelectric}.
Other spin--phonon mechanisms include magnon--phonon hybridization
\cite{Le2025,PhysRevB.99.184442,PhysRevB.65.014409,Bozhko2020}
and spin--strain coupling
\cite{Ovartchaiyapong2014,PhysRevB.71.060407,PhysRevB.103.L140402}.
Bare ionic phonon magnetic moments are typically of order the
nuclear magneton \cite{Juraschek2019}, but electronic contributions
can enhance them to the Bohr-magneton scale
\cite{Ren2021,Zhang2023,Chaudhary2024,Chen2025,Xue2025,Chen2026}
through electron-phonon interaction mechanisms including spin--orbit coupling
\cite{Hamada2020,Yao2025} and the phonon inverse Faraday effect
\cite{Shabala2024,Merlin2025}.
Experiments indicate large effective moments
\cite{Cheng2020,Hernandez2023}, including a transient
$0.1\,\mu_B$ per unit cell in driven SrTiO$_3$
\cite{Basini2024}.
Driven CeF$_3$ exhibits spin polarization equivalent to a
$1\,\mathrm{T}$ field \cite{Luo2023}, while predicted effective
fields reach $100\,\mathrm{T}$ under suitable driving conditions
\cite{Juraschek2022,Merlin2025}. Strong spin--phonon coupling has also been studied
in rare-earth paramagnets, where light-driven phonon
chirality can induce spontaneous magnetization
\cite{Ren2024}.
 
Theoretical studies predict temperature-independent $R^{-3}$
spin interactions in three dimensions from local spin bilinears
coupled to lattice deformations \cite{Sugihara1959,Nakane2024},
including strain and lattice rotations \cite{Nakane2024}.
Other proposals use shared mechanical modes to generate
collective interactions and squeezing \cite{Bennett2013},
while displacement-modulated electronic exchange has been
studied theoretically in ferromagnets \cite{Miranda2025}.
For valence-electron-mediated spin--displacement coupling,
Ref.~\cite{Fransson2026} predicts anisotropic bilinear
interactions with acoustic envelopes $R^{-(d-1)}$ in $d$
dimensions, finite at low temperature and linear in temperature
at high temperature. 
A related electron--chiral-phonon interaction involving
two-phonon processes has also been proposed as a
mechanism for unconventional superconductivity
\cite{Gao2023}.
Yokoyama predicted phonon-mediated Ising exchange through
$S^zL_{\mathrm{ph}}^z$ coupling in an isotropic continuum
with degenerate circularly polarized modes
\cite{Yokoyama_JPSJ_2024}.
At fixed separation $R$, the acoustic contribution in this
model scales as $T^2/R$ at low temperature and $T/R^2$
at high temperature.
Dispersionless optical modes yield an $R^{-3}$ envelope
with a thermally activated amplitude at low temperature
and a linear dependence on $T$ at high temperature.
Both contributions vanish as $T\to0$.
Recent theory has, however, identified phonon angular-momentum
vacuum fluctuations in time-reversal- and inversion-symmetric
crystals, despite vanishing mean angular momentum
\cite{Benedetta2026}.

Here, we show that vacuum fluctuations of phonon angular
momentum mediate a long-range Ising interaction between
localized spins in an electronic insulator, even when individual
phonon modes carry no mean angular momentum.
In a two-dimensional hexagonal lattice model, the interaction
has a nonoscillatory $R^{-3}$ tail at zero temperature and
vanishes between distinct sites in the classical high-$T$ limit.

\PRLsection{Phonon-mediated spin interaction formalism}
We consider two localized magnetic impurities adsorbed on a
two-dimensional insulating crystal, at in-plane positions
$\mathbf R_i=\mathbf R_{l_i}+\boldsymbol\tau_{\alpha_i}$,
where $l_i$ and $\alpha_i$ label the adsorption unit cell and
sublattice, respectively.
The local lattice AM is
\begin{equation}
L_{l\alpha}^{z} = \hbar \ell^z_{l\alpha}
=M_\alpha 
\left(\mathbf u_{l\alpha}\times
\dot{\mathbf u}_{l\alpha}\right)_z .
\end{equation}
We describe its coupling to the impurity spins phenomenologically as
$H_{\rm s-ph}
=\sum_{i=1}^{2}\sum_{l,\alpha}
g_{i,l\alpha}\,s_i^z\ell_{l\alpha}^{z}$,
where $s_i^z=S_i^z/\hbar$ is dimensionless,
and $g_{i,l\alpha}$ has dimensions of energy.
This interaction is time-reversal even because both spin
and lattice angular momentum are time-reversal odd.
For the in-plane lattice motion considered here, it couples
their out-of-plane components.
The effective vertex includes the magnetostatic field of ionic
motion and electronically mediated contributions. Spin--orbit
and electron--phonon coupling allow lattice rotations to act
on electronic spins through an effective magnetic field
\cite{Hamada2020,Yao2025,Shabala2024,Merlin2025}.
Electronic orbital magnetization can strongly enhance the
phonon magnetic response beyond the classical ionic estimate
\cite{Ren2021,Zhang2023,Cheng2020,Hernandez2023,Luo2023,
Basini2024,Chaudhary2024,Chen2025,Chen2026}.
For equivalent impurities in a local adsorption geometry,
we adopt
$g_{i,l\alpha}\simeq
g_{\alpha_i}\delta_{l,l_i}\delta_{\alpha,\alpha_i}$,
giving
\begin{equation}
H_{\rm s-ph}
=\sum_{i=1}^{2}g_{\alpha_i}\,
s_i^z\ell_{l_i\alpha_i}^{z}.
\label{eq:local_spin_phonon}
\end{equation}
Here, $g_\alpha=g_\alpha^{\rm ion}+g_\alpha^{\rm el}$
includes ionic and electronic contributions and depends
on the adsorption environment.
Within a rigid-ion description and for equivalent local
coupling geometries, the ionic contribution scales as
$g_\alpha^{\rm ion}\propto Z_\alpha/M_\alpha$,
where $Z_\alpha$ is the signed net ionic charge and
$M_\alpha$ the ionic mass.
For a neutral unit cell containing one ion on each
sublattice, $Z_A+Z_B=0$; nonzero charges therefore imply
$g_A^{\rm ion}g_B^{\rm ion}<0$.
The electronic contribution need not obey this
charge-to-mass scaling and may dominate the ionic term.
We therefore treat the real couplings $g_\alpha$
phenomenologically, without imposing their relative sign.
Assuming an adiabatic electronic response on the relevant
phonon timescales, we take $g_\alpha$ to be frequency independent.

We obtain the phonon frequencies $\omega_{\mathbf q\lambda}$
and polarization vectors $\bm\epsilon_\lambda(\mathbf q)$
from the eigenvalue equation
\mbox{$\hat D(\mathbf q)\bm\epsilon_\lambda(\mathbf q)
=\omega_{\mathbf q\lambda}^{2}\bm\epsilon_\lambda(\mathbf q)$},
where $\hat D(\mathbf q)$ is the dynamical matrix.
Each eigenvector
\mbox{$\bm\epsilon_\lambda
=(\bm\epsilon_{1\lambda},\ldots,\bm\epsilon_{n\lambda})^{T}$}
contains the polarization components on the $n$ sublattices,
with normalization
\mbox{$\bm\epsilon_\lambda^\dagger(\mathbf q)
\bm\epsilon_{\lambda'}(\mathbf q)=\delta_{\lambda\lambda'}$}. Time-reversal symmetry gives
\mbox{$\omega_{-\mathbf q\lambda}=\omega_{\mathbf q\lambda}$};
we choose the gauge
\mbox{$\bm\epsilon_{\alpha\lambda}(-\mathbf q)
=\bm\epsilon_{\alpha\lambda}^{*}(\mathbf q)$}.
We describe each phonon mode using dimensionless canonical
quadratures. Specifically, we define
\mbox{$Q_{\mathbf q\lambda}(t)
=[a_{\mathbf q\lambda}(t)+a^\dagger_{-\mathbf q\lambda}(t)]/\sqrt{2}$}
for displacement and
\mbox{$P_{\mathbf q\lambda}(t)
=[a_{\mathbf q\lambda}(t)-a^\dagger_{-\mathbf q\lambda}(t)]/(i\sqrt{2})$}
for the conjugate momentum.
In the harmonic approximation, the mode operators evolve as
$a_{\mathbf q\lambda}(t)
=a_{\mathbf q\lambda}e^{-i\omega_{\mathbf q\lambda}t}$
and
$a^\dagger_{-\mathbf q\lambda}(t)
=a^\dagger_{-\mathbf q\lambda}e^{i\omega_{\mathbf q\lambda}t}$.
In terms of these quadratures, the atomic displacement
and velocity operators follow
\begin{equation}
\begin{bmatrix}
\mathbf u_{l\alpha}(t)\\[2pt]
\dot{\mathbf u}_{l\alpha}(t)
\end{bmatrix}
\!=\!
\sum_{\mathbf q\lambda}
u_{\alpha,\mathbf{q}\lambda}\,
\bm\epsilon_{\alpha\lambda}(\mathbf q)
e^{i\mathbf q\cdot(\mathbf R_l+\bm\tau_{\alpha})}
\begin{bmatrix}
Q_{\mathbf q\lambda}(t)\\[2pt]
\omega_{\mathbf q\lambda}P_{\mathbf q\lambda}(t)
\end{bmatrix}\!.\!
\label{eq:phonon_displacement_velocity}
\end{equation}
with the mode-resolved displacement prefactor
\mbox{$u_{\alpha,\mathbf q\lambda}
=\sqrt{\hbar/(NM_\alpha\omega_{\mathbf q\lambda})}$},
where $N$ is the number of unit cells.
For static impurity spins, we introduce the quadrature field
$\Phi_{\mathbf q\lambda}=(Q_{\mathbf q\lambda},
P_{\mathbf q\lambda})^T$
and its Matsubara components
$\Phi_{\mathbf q\lambda}(i\nu_n)
=(\beta\hbar)^{-1/2}\int_0^{\beta\hbar}d\tau\,
e^{i\nu_n\tau}\Phi_{\mathbf q\lambda}(\tau)$,
where $\nu_n=2\pi n/(\beta\hbar)$ and
$\beta=(k_{\rm B}T)^{-1}$.
The dimensionless Euclidean action
$\mathcal S=\mathcal S_0+\mathcal S_{\rm int}$
contains the free-phonon term
\begin{equation}
\mathcal S_0
=\frac12\sum_{\mathbf q\lambda n}
\Phi_{\mathbf q\lambda}^{\dagger}(i\nu_n)
\hat{\mathcal D}_{\lambda}^{-1}(\mathbf q,i\nu_n)
\Phi_{\mathbf q\lambda}(i\nu_n),
\label{eq:free_phonon_action}
\end{equation}
and the interaction term
\begin{align}
\mathcal S_{\rm int}
&=\frac{1}{2N\hbar}\sum_{i=1}^{2}s_i^z
\sum_{\mathbf q\mathbf q'\lambda\lambda'n}
e^{i(\mathbf q-\mathbf q')\cdot\mathbf R_i}
\nonumber\\[-2pt]
&\quad\times
\Phi_{\mathbf q'\lambda'}^{\dagger}(i\nu_n)
\hat{\mathcal L}_{\lambda\lambda'}^{(i)}
(\mathbf q,\mathbf q')
\Phi_{\mathbf q\lambda}(i\nu_n).
\label{eq:interaction_action_phase_space}
\end{align}
Here,
$\hat{\mathcal D}_{\lambda}^{-1}
=\begin{bmatrix}
\omega_{\mathbf q\lambda}&\nu_n\\
-\nu_n&\omega_{\mathbf q\lambda}
\end{bmatrix}$
is the inverse free-phonon propagator, and the spin-phonon interaction vertex
\begin{equation}
\hat{\mathcal L}_{\lambda\lambda'}^{(i)}
(\mathbf q,\mathbf q')
=
\begin{bmatrix}
0&g_{\lambda'\lambda}^{(i)*}(\mathbf q',\mathbf q)\\
g_{\lambda\lambda'}^{(i)}(\mathbf q,\mathbf q')&0
\end{bmatrix}
\label{eq:interaction_vertex}
\end{equation}
contains the mode-resolved coupling
\begin{equation}
g_{\lambda\lambda'}^{(i)}(\mathbf q,\mathbf q')
=
g_{\alpha_i}
\sqrt{\frac{\omega_{\mathbf q'\lambda'}}
{\omega_{\mathbf q\lambda}}}\,
[\bm\epsilon_{\alpha_i\lambda}(\mathbf q)
\times
\bm\epsilon_{\alpha_i\lambda'}^*(\mathbf q')]_z .
\label{eq:spin_phonon_vertex}
\end{equation}
The vertex satisfies
\mbox{$\hat{\mathcal L}_{\lambda\lambda'}^{(i)\dagger}
(\mathbf q,\mathbf q')
=\hat{\mathcal L}_{\lambda'\lambda}^{(i)}
(\mathbf q',\mathbf q)$}.
Its diagonal component,
\mbox{$g_{\lambda\lambda}^{(i)}(\mathbf q,\mathbf q)
=-ig_{\alpha_i}\ell_{\alpha_i\lambda}^z(\mathbf q)$},
probes the sublattice-resolved phonon angular momentum
\mbox{$\ell_{\alpha\lambda}^z(\mathbf q)
=i[\bm\epsilon_{\alpha\lambda}(\mathbf q)
\times\bm\epsilon_{\alpha\lambda}^*(\mathbf q)]_z$}.
We retain the full momentum and branch dependence,
extending the degenerate circular-mode treatment of
Ref.~\cite{Yokoyama_JPSJ_2024}.
Integrating out the Gaussian phonon fields and expanding
the resulting spin action to second order in $g_\alpha$
gives an Ising interaction between the impurities in the free energy \mbox{$F_{\rm eff}^{(12)} =J(\mathbf R)\,s_1^z s_2^z$} with \mbox{$\mathbf R=\mathbf R_1-\mathbf R_2$}. The connected two-phonon bubble defines the static
exchange kernel
\begin{align}
\chi(\mathbf k)
&=-\frac{1}{2N\beta\hbar^2}
\sum_{\mathbf q,i\nu_n}\sum_{\lambda\lambda'}
\operatorname{tr}\big[
\hat{\mathcal D}_{\lambda}(\mathbf q,i\nu_n)
\hat{\mathcal L}_{\lambda\lambda'}^{(1)}
(\mathbf q,\mathbf q+\mathbf k)
\nonumber\\
&\qquad\times
\hat{\mathcal D}_{\lambda'}(\mathbf q+\mathbf k,i\nu_n)
\hat{\mathcal L}_{\lambda'\lambda}^{(2)}
(\mathbf q+\mathbf k,\mathbf q)
\big],
\label{eq:chi}
\end{align}
The trace is over quadratures, and the RKKY exchange coupling reads
\mbox{$J(\mathbf R)=N^{-1}\sum_{\mathbf k}
\chi(\mathbf k)e^{i\mathbf k\cdot\mathbf R}$},
with \mbox{$N^{-1}\sum_{\mathbf k}\to
\int_{\rm BZ}d^2\mathbf k/A_{\rm BZ}$} in the thermodynamic limit
and $A_{\rm BZ}$ the Brillouin-zone area. For impurities coupled locally to sublattices
$\alpha$ and $\beta$, performing the Matsubara sum
in Eq.~\eqref{eq:chi} gives
$\chi(\mathbf{k})=\chi_{\alpha\beta}(\mathbf{k})$,
where the finite-temperature sublattice-resolved
 susceptibility is 
\begin{align}\label{eq:chi_ab}
\chi_{\alpha\beta}(\mathbf k)
&=-\frac{g_{\alpha} g_{\beta}}{2 N} \sum_{\mathbf{q}}
\sum_{\lambda\lambda'} 
{\cal K}(\hbar\omega_{\mathbf q,\lambda},
         \hbar\omega_{\mathbf q+\mathbf k,\lambda'};T)
         \nonumber\\
&\times W^{\alpha}_{\lambda\lambda'} (\mathbf{q}+\mathbf{k},\mathbf{q})
W^{\beta\ast}_{\lambda\lambda'} (\mathbf{q}+\mathbf{k},\mathbf{q}), 
\end{align}
where $\alpha,\beta$ denote basis indices within the unit cell
(e.g., the $A$ and $B$ sublattices of a honeycomb lattice).
The angular-momentum vertex connecting phonon modes at momenta
$\mathbf q$ and $\mathbf q+\mathbf k$ is defined as $W^\alpha_{\lambda\lambda'}(\mathbf q+\mathbf k,\mathbf q)
=
\bm\epsilon^\dagger_{\alpha,\lambda'}(\mathbf q+\mathbf k)
\hat\sigma_y
\bm\epsilon_{\alpha,\lambda}(\mathbf q)$, 
where $\bm\epsilon_{\alpha,\lambda}(\mathbf q)$ is the phonon
polarization vector on basis site $\alpha$ for branch $\lambda$
and momentum $\mathbf q$.
The kernel contains vacuum and thermal contributions,
with the first term representing the vacuum contribution:
\begin{align}
{\cal K}(x,y;T)
&=\frac{(y-x)^2}{2xy(y+x)} +
\frac{2[n_B(x)-n_B(y)]}{y-x}
&\nonumber\\&+\frac{y-x}{y+x}
\left[\frac{n_B(x)}{x}-\frac{n_B(y)}{y}\right].
\end{align}
Here, \mbox{$n_B(x)=(e^{\beta x}-1)^{-1}$} is the Bose--Einstein
distribution.
For \mbox{$x,y>0$}, the thermal contribution 
vanishes as \mbox{$T\to0$}, leaving a vacuum kernel 
\begin{equation}\label{eq:K_T0}
 {\cal K}(x,y;T\to0)
=\frac{(y-x)^2}{2xy(y+x)} 
\end{equation}
 that vanishes
for degenerate phonon pairs. In the opposite limit, \mbox{$k_BT\gg x,y$}, we have 
\begin{equation}\label{eq:K-high-T}
{\cal K}(x,y;T\to \infty)
\simeq k_BT\left(\frac{1}{x^2}+\frac{1}{y^2}\right) + {\cal O}(T^{-1}).
\end{equation} 
The full branch and momentum structure of
$\chi_{\alpha\beta}(\mathbf k)$ supports a finite zero-temperature
interaction, absent in the degenerate circular-mode model of
Ref.~\cite{Yokoyama_JPSJ_2024}.
The vacuum contribution arises from virtual phonon pairs with unequal frequencies and nonzero angular-momentum matrix elements; at finite momentum transfer, such pairs exist even when acoustic branches have equal velocities.

Because each vertex $W^\alpha_{\lambda\lambda'}(\mathbf q+\mathbf k,\mathbf q)$ couples phonon modes at $\mathbf q$ and
$\mathbf q+\mathbf k$, the response probes nonlocal angular-momentum
correlations across the Brillouin zone, which can remain finite even
when individual modes carry no mean angular momentum. 
At zero temperature, the kernel vanishes for equal-frequency pairs,
eliminating momentum-local intraband contributions at zero momentum transfer.
Consequently, the vacuum response is governed not by the local angular
momentum $\ell_z(\mathbf q)$ of chiral valley modes, but by interbranch
and momentum-nonlocal intrabranch correlations, predominantly involving
low-energy acoustic phonons. 
The acoustic origin of the nonanalytic response establishes
a universal long-distance scaling exponent, while its
amplitude depends on microscopic spin--phonon couplings,
atomic masses, and elastic parameters.

\PRLsection{Phononic RKKY interactions on a hexagonal lattice}
We apply the phononic RKKY formalism to spin impurities coupled to a bipartite hexagonal lattice, a minimal setting relevant to the in-plane phonons of monolayer graphene, h-BN, and transition-metal dichalcogenides. We adopt the nearest-neighbor force-constant model of Ref.~\cite{Rostami2022}, with sublattice masses \mbox{\(M_A\)} and \mbox{\(M_B\)}. The three nearest-neighbor bond vectors are \mbox{\(\boldsymbol{\delta}_j=a(\cos\theta_j,\sin\theta_j)\)}, where $a$ is the bond length, \mbox{\(\theta_j=2\pi(j-1)/3\)} and \mbox{\(j=1,2,3\)}.
The corresponding bond-stiffness matrices are
\begin{equation}
\hspace{-2mm}\hat{\mathcal C}_j
=
\begin{bmatrix}
\mathcal C_r\cos^2\theta_j+\mathcal C_t\sin^2\theta_j
&
(\mathcal C_r-\mathcal C_t)\sin\theta_j\cos\theta_j
\\[3pt]
(\mathcal C_r-\mathcal C_t)\sin\theta_j\cos\theta_j
&
\mathcal C_r\sin^2\theta_j+\mathcal C_t\cos^2\theta_j
\end{bmatrix}
\end{equation}
where \mbox{\(\mathcal C_r\)} and \mbox{\(\mathcal C_t\)} denote the radial (bond-stretching) and transverse stiffnesses, respectively. The mass-normalized dynamical matrix is then
\begin{equation}
\hat{D}(\mathbf{q}) 
=
\sum_{j=1}^{3}
\begin{bmatrix}
\dfrac{\hat{\mathcal C}_j}{M_A}
&
-\dfrac{\hat{\mathcal C}_j e^{i\mathbf q\cdot\boldsymbol{\delta}_j}}{\sqrt{M_A M_B}}
\\[8pt]
-\dfrac{\hat{\mathcal C}_j e^{-i\mathbf q\cdot\boldsymbol{\delta}_j}}{\sqrt{M_A M_B}}
&
\dfrac{\hat{\mathcal C}_j}{M_B}
\end{bmatrix}.
\end{equation}
Diagonalizing the dynamical matrix yields the phonon frequencies \mbox{\(\omega_{\mathbf q\lambda}\)} and polarization vectors \mbox{\(\bm{\epsilon}_{\lambda}(\mathbf q)\)}, from which the phonon angular momentum $\ell^z_{\lambda}(\mathbf q)$ is obtained. Figure~\ref{fig:1}(b) shows the angular-momentum-resolved phonon dispersion along the high-symmetry path \mbox{\(K-\Gamma-K'\)}, with color and line thickness encoding, respectively, the sign and magnitude of the projected phonon angular momentum. 
The dashed curves correspond to equal sublattice masses, \mbox{\(M_A=M_B\)}, for which inversion symmetry is restored and the phonon angular momentum vanishes throughout the Brillouin zone. The solid curves show the inversion-broken case, \mbox{\(M_A\neq M_B\)}, where a gap opens at the \mbox{\(K\)} and \mbox{\(K'\)} valleys and the phonon angular momentum becomes finite, reaching its maximum magnitude at the valleys while vanishing at \mbox{\(\Gamma\)} by time-reversal symmetry.

\begin{figure}[t]
    \centering
    \includegraphics[width=\columnwidth]{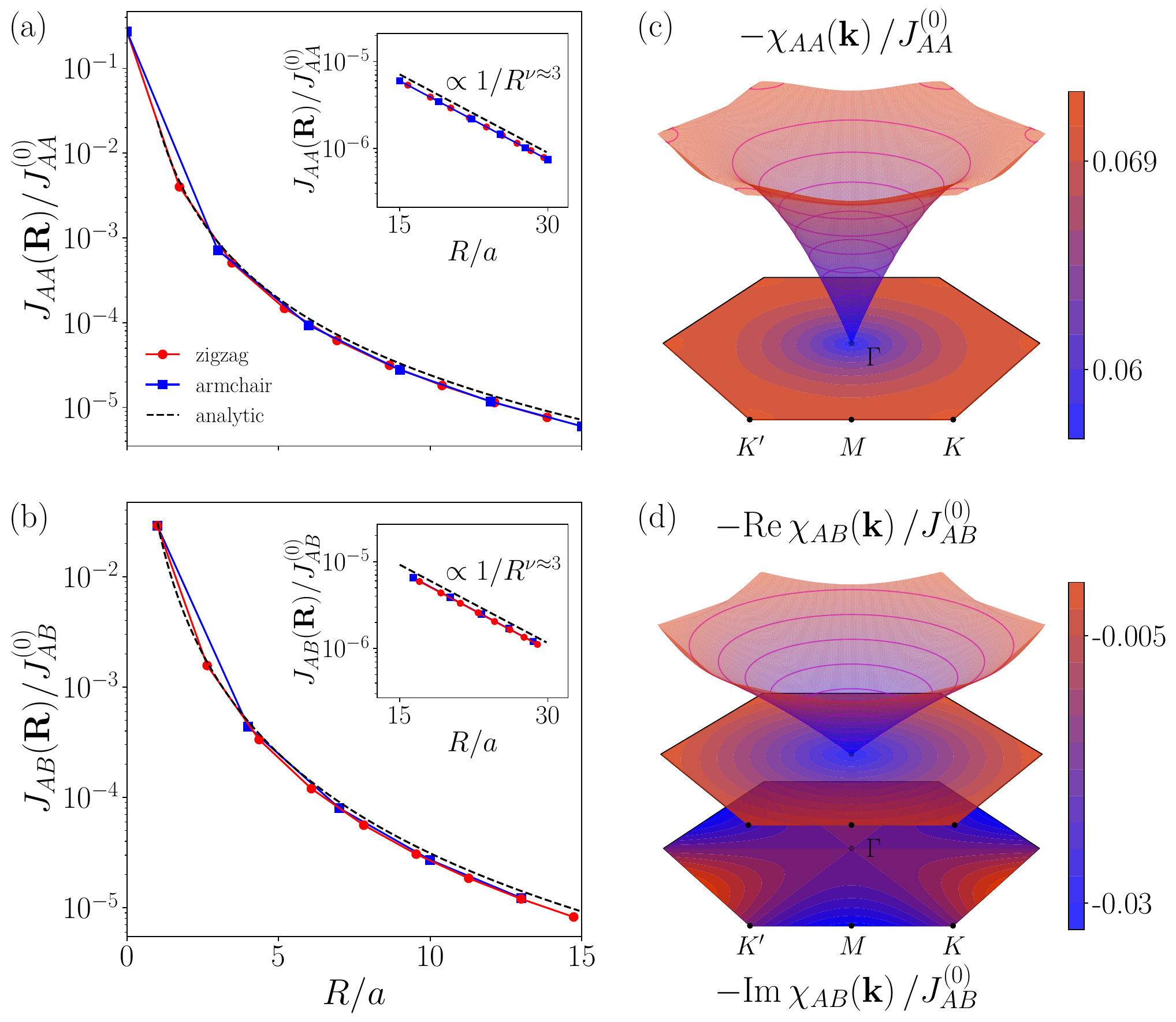}
\caption{
Phonon-mediated exchange at zero temperature.
(a,b) Dimensionless couplings $\tilde J_{AA}(\mathbf R)$
and $\tilde J_{AB}(\mathbf R)$ for impurity pairs
separated along the zigzag (red) and armchair (blue)
directions. Dashed curves show the analytical
long-distance approximation.
Insets: log--log plots illustrating the asymptotic
$R^{-3}$ decay.
(c,d) Momentum-space exchange kernels:
$-\chi_{AA}(\mathbf k)$ in (c), and
$-\operatorname{Re}\chi_{AB}(\mathbf k)$ and
$-\operatorname{Im}\chi_{AB}(\mathbf k)$ in (d),
normalized by
$J^{(0)}_{\alpha\beta}=g_\alpha g_\beta/(\hbar\omega_0)$.
The cone-like nonanalyticity near $\Gamma$ in
$\chi_{AA}$ and $\operatorname{Re}\chi_{AB}$
produces the long-distance $R^{-3}$ tail.
Force constants and ionic masses as in Fig.~\ref{fig:1}.
}
    \label{fig:2}
\end{figure}

Figure~\ref{fig:2} shows the phononic RKKY interaction on the
hexagonal lattice. Impurity exchange implies
$J_{AB}(\mathbf R)=J_{BA}(-\mathbf R)$, while AA and BB
configurations are equivalent when the host and coupling
preserve sublattice-exchange symmetry.
We present AA and AB as representative configurations along the armchair ($x$)
and zigzag ($y$) directions. We define the dimensionless exchange $\tilde J_{\alpha\beta}(\mathbf R) = J_{\alpha\beta}(\mathbf R)/J^{(0)}_{\alpha\beta}$, where \mbox{$J^{(0)}_{\alpha\beta} = g_\alpha g_\beta/\hbar\omega_0$} is the phonon-mediated exchange scale.
The characteristic phonon frequency is
$\omega_0=\sqrt{2\mathcal{C}_r/M}$,
where \mbox{$M=M_A+M_B$}.
Although dominated by acoustic phonons, the dimensionless
coupling $\tilde J_{\alpha\beta}$ retains a mass-ratio
dependence through the sublattice polarization weights. The acoustic sublattice weights give
\mbox{$J_{\alpha\beta}\propto M_\alpha M_\beta/M^2$},
in addition to the mass dependence of the sound velocities.
Thus, for equal couplings,
$J_{BB}/J_{AA}=(M_B/M_A)^2$ asymptotically.
%We set $M_B/M_A=1.3$, corresponding approximately to hBN, with boron on sublattice $A$ and nitrogen on sublattice $B$.

For both AA and AB configurations,
Fig.~\ref{fig:2}(a,b) shows
\mbox{$\tilde J_{\alpha\beta}(\mathbf R)>0$}
at all nonzero $R$ examined
\footnote{The on-site response $\tilde J^{AA}(\mathbf 0)<0$ contrasts with the positive off-site exchange and lies outside the $R^{-3}$ asymptote.}. The sign of the exchange therefore follows that of $g_\alpha g_\beta$.
Same-sublattice pairs are antiferromagnetically coupled,
whereas opposite-sublattice pairs are antiferromagnetic
for $g_Ag_B>0$ and ferromagnetic for $g_Ag_B<0$.
The exchange magnitudes are nearly identical along the
zigzag and armchair directions (the $x$ and $y$ axes), reflecting the near-isotropy of the interaction. The log-log insets of Fig.~\ref{fig:2}(a,b) reveal a universal, 
isotropic $R^{-3}$ decay for both configurations. This isotropic asymptotic scaling points to a low-energy, long-wavelength origin, where lattice
anisotropy becomes negligible. Unlike the exponentially suppressed electron-mediated
exchange in an insulator, this algebraic tail allows the phononic contribution to dominate at sufficiently large separations.
Our numerical analysis identifies acoustic phonons near
$\Gamma$ as the origin of the leading nonanalytic
small-momentum correction
$\Delta\chi_{\alpha\beta}(\mathbf k)
=\chi_{\alpha\beta}(\mathbf k)-\chi_{\alpha\beta}(\mathbf 0)$.
Neglecting terms of second order in $v_{\rm LA}-v_{\rm TA}$,
we obtain (\emph{see End Matter})
\begin{equation}\label{eq:Dchi}
\hspace{-2mm}\Delta\chi_{\alpha\beta}(\mathbf k)
\simeq\gamma_{\alpha\beta}|\mathbf k|,
\quad
\gamma_{\alpha\beta}\simeq
-\frac{3\sqrt{3}a^2g_\alpha g_\beta M_\alpha M_\beta}
{16\hbar(v_{\rm LA}+v_{\rm TA})M^2}.
\end{equation}
With ${\cal C}_\pm={\cal C}_r\pm{\cal C}_t$ and
$M=M_A+M_B$, the acoustic velocities are
\mbox{$v_{\rm LA,TA}^2=
3a^2[2{\cal C}_+ -{\cal C}_-^2/{\cal C}_+
\pm{\cal C}_-]/(8M)$}, 
where the upper (lower) sign corresponds to the
longitudinal (transverse) acoustic mode, LA (TA). 
The nonanalytic $|\mathbf k|$ dependence produces an
asymptotic $R^{-3}$ decay upon Fourier transformation.
The approximate analytical prediction of Eq.~\eqref{eq:Dchi} agrees well with the full-Brillouin-zone numerical results [Fig.~\ref{fig:2}(a,b)] and captures their long-distance scaling, confirming the long-wavelength origin of the interaction. The residual discrepancy arises from the equal-velocity approximation.
Unlike Ref.~\cite{Yokoyama_JPSJ_2024}, which predicts a vanishing zero-temperature interaction within a degenerate
circular-phonon model, our momentum-resolved treatment reveals a finite vacuum-mediated exchange arising from
both intra- and interbranch acoustic processes with unequal frequencies, for which the vacuum kernel remains nonzero.

This leading cone-like dependence is illustrated numerically in Fig.~\ref{fig:2}(c,d) for the AA and AB configurations, respectively.  As can also be seen in Fig.~\ref{fig:2}(c,d), the susceptibility $\chi_{AA}(\mathbf{k})$ is purely real, whereas $\chi_{AB}(\mathbf{k})$ exhibits an even real part, $\mathrm{Re}[\chi_{AB}(-\mathbf{k})]=\mathrm{Re}[\chi_{AB}(\mathbf{k})]$, and an odd imaginary part, $\mathrm{Im}[\chi_{AB}(-\mathbf{k})]=-\mathrm{Im}[\chi_{AB}(\mathbf{k})]$.
The imaginary part does not contribute to the leading
isotropic $|\mathbf{k}|$ nonanalyticity and hence does
not modify the leading $R^{-3}$ tail. Accordingly, in both the AA configuration and the real part of the AB configuration, the dispersion is linear over a wide momentum range around the center of the Brillouin zone, becoming increasingly anisotropic and flatter away from the zone center.  
This universal cone-like nonanalyticity arises from intra- and 
interbranch acoustic phonon contributions (\emph{see End Matter}). 
Its location at the BZ center accounts for the nonoscillatory 
long-range tail, in contrast to the $2k_F$ oscillations of 
conventional electronic RKKY exchange.

\begin{figure}[t]
    \centering
    \includegraphics[width=1\linewidth]{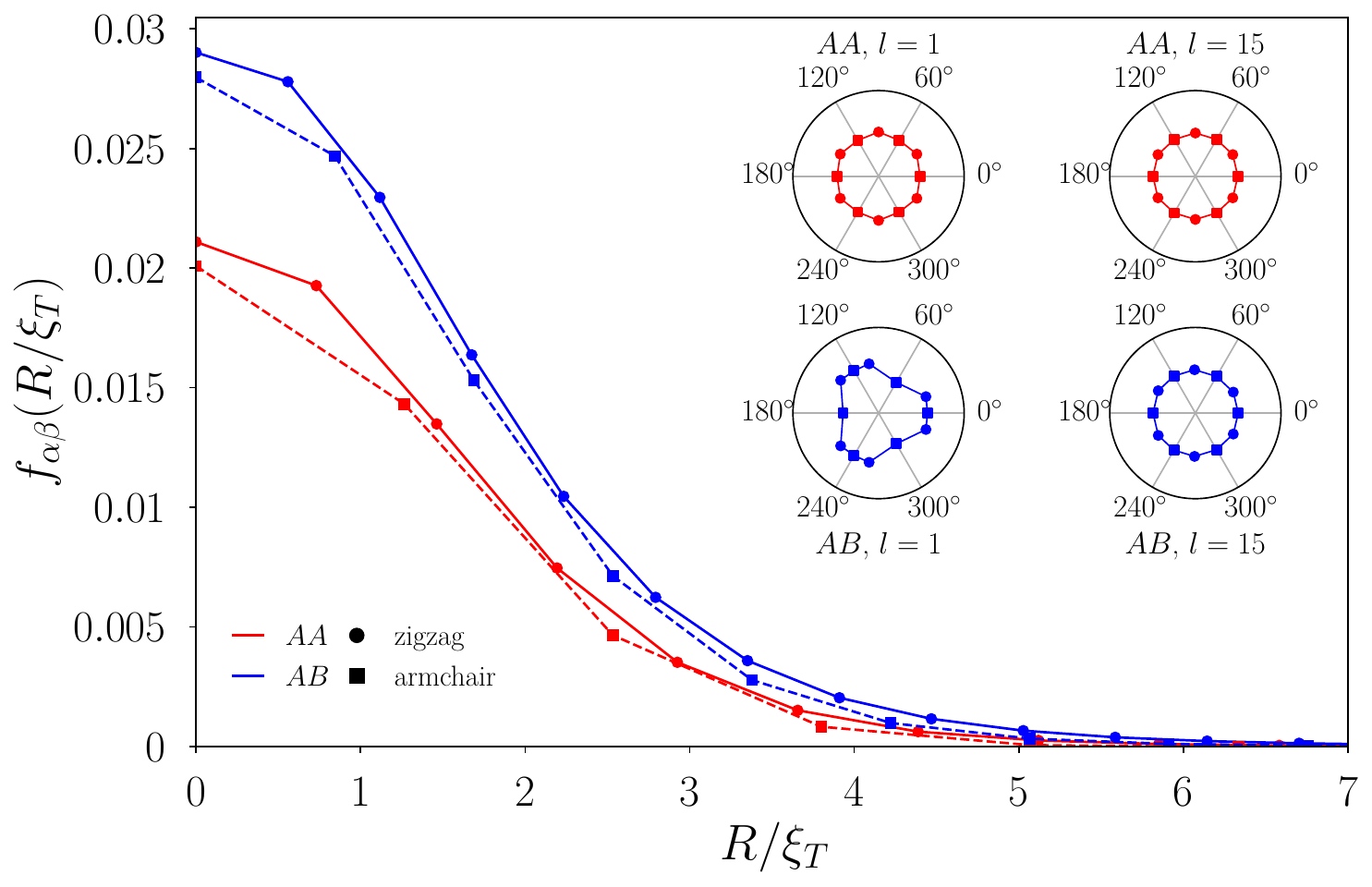}
\caption{
Thermal scaling function $f_{\alpha\beta}(R/\xi_T)$
for AA (red) and AB (blue) impurity pairs, with
$\xi_T=\hbar v_{\rm TA}/(2\pi k_BT)$.
Circles (squares) denote separations along the zigzag
(armchair) direction.
Insets: angular dependence of the zero-temperature exchange
at $l=1$ and $l=15$, illustrating emergent isotropy
at large separations.
Along the zigzag direction, $R_l=l\sqrt{3}a$.
Model parameters are the same as in Fig.~\ref{fig:1}.
}
\if0
\caption{
Thermal scaling function $f_{\alpha\beta}(R/\xi_T)$
for AA (red) and AB (blue) impurity pairs, with thermal length
$\xi_T$.
Circles and squares denote separations along the
zigzag and armchair directions, respectively.
Insets: polar plots of the zero-temperature exchange
at $l=1$ and $l=15$, illustrating the approach to
isotropy at large separations.
Along the zigzag direction, $R_l=l\sqrt{3}a$.
Force constants and ionic masses are the same as
in Fig.~\ref{fig:1}.
}
\fi
    \label{fig:3}
\end{figure}

For $R\gg a$, the RKKY coupling approaches the
isotropic scaling form at finite temperature
\begin{equation}
 J_{\alpha\beta}(\mathbf R)
\simeq \frac{g_\alpha g_\beta}{\hbar\omega_0}
\frac{f_{\alpha\beta}(R/\xi_T)}{(R/a)^3},
\end{equation}
where $f_{\alpha\beta}(x)$ is a dimensionless scaling function
and $\xi_T=\hbar v_{\rm TA}/(2\pi k_BT)$ is the characteristic
thermal length associated with the lowest nonzero bosonic
Matsubara frequency.
Since $v_{\rm TA}<v_{\rm LA}$, transverse acoustic modes
have larger thermal occupations at a given small wavevector.
The mass and force-constant ratios, including their effect
on $v_{\rm LA}/v_{\rm TA}$, remain implicit parameters
of $f_{\alpha\beta}$.
Figure~\ref{fig:3} shows $f_{\alpha\beta}$ for AA and AB
pairs along the zigzag and armchair directions.
The nearly coincident curves for the two directions demonstrate the isotropic character of the long-distance response, with a larger normalized coupling amplitude for AB pairs.
The zero-temperature directional plots (insets) further
illustrate how lattice-scale anisotropy at short separations
vanishes at large distances.
In the quantum regime $a\ll R\ll\xi_T$, the scaling
function approaches a nonzero constant, recovering the
vacuum $R^{-3}$ tail.
Increasing temperature at fixed $R$ drives the
system through a crossover at $R\sim\xi_T$, beyond which
the interaction is rapidly suppressed.

In the classical high-temperature limit,
Eq.~\eqref{eq:K-high-T} and completeness of the phonon
eigenvectors make the leading intersublattice susceptibility
vanish, while the leading intrasublattice susceptibility
becomes independent of momentum.
Its Fourier transform therefore gives an AA contact term,
whose prefactor depends on temperature, while the leading
classical AB contribution is zero.
Consequently, the exchange between distinct adsorption
sites vanishes as $T\to\infty$ (\emph{see End Matter}).

\PRLsection{Outlook and experimental signatures}%
Promising platforms include atomically assembled spin pairs on
insulating surfaces and spin defects in hexagonal insulators,
such as color centers in h-BN. Moiré materials offer
additional opportunities to enhance phonon-mediated exchange
through reduced acoustic velocities and soft phason
modes~\cite{Koshino2019,Ochoa2019,Gao2022}.
Twist-controlled phonon-band flattening and low-energy
chiral modes may further enable engineering of phonon
angular-momentum fluctuations
~\cite{Suri2021,Liu2022,Cappelluti2023}.
The predicted interaction could be probed through
electron-spin resonance spectroscopy of assembled
spin pairs~\cite{Yang2017,Bae2018,Choi2017,Phark2023}
or optically detected double electron--electron resonance
of defect spins~\cite{Dolde2013,Degen2021}.
Recent demonstrations of optical readout and coherent
control of individual h-BN defects~\cite{Stern2024}
and coupling between distinct spin species
~\cite{Scholten2024} provide promising experimental
capabilities.

Since magnetic dipolar interactions also exhibit an
$R^{-3}$ decay for out-of-plane moments, the power
law alone cannot identify the phononic mechanism.
Distinct signatures include sublattice-dependent exchange,
which can become ferromagnetic for AB pairs when
$g_Ag_B<0$, isotope sensitivity, and thermal suppression,
in contrast to the temperature-independent dipolar
interaction. The quantum regime requires
$ k_BT\ll\hbar v_{\rm TA}/2\pi R$, favouring cryogenic
measurements at nanometre separations.
For an illustrative coupling $g\sim2$ meV,
motivated by phenomenological spin--phonon estimates
\cite{Hamada2020Rotoelectric,Gao2023,Ren2024},
our model predicts $|J|/h\sim26$ kHz at $R\sim3$ nm, 
below the corresponding dipolar scale.
Stronger spin--phonon coupling and softer acoustic modes
could enhance the exchange.  The latter is exemplified by MoS$_2$, which has acoustic velocities of $(v_{LA},v_{TA})=(6.7,\, 4.2)\,\mathrm{km/s}$  and the masses $(M_A,M_B)=(95.95,\,64.12)\,\mathrm{u}$ \cite{Kaasbjerg2013Acoustic}, yielding $|J|/h\sim183\,\mathrm{kHz}$. Beyond the present Ising model, in-plane phonon angular momentum 
can enable XY and symmetry-allowed Dzyaloshinskii--Moriya interactions. 
The inverse-frequency enhancement of the vacuum kernel in 
Eq.~\eqref{eq:K_T0} suggests that interbranch processes involving 
soft phonons near structural instabilities or charge-density-wave 
quantum critical points~\cite{Knowles2020,Shen2023,Hinlopen2024}
could substantially enhance the exchange.
Engineering roton-like phonon dispersions through translational--rotational 
hybridization or beyond-nearest-neighbor elastic interactions
~\cite{Kishine2020,Chen2021} offers a complementary route to controlling 
vacuum-mediated magnetic interactions.

\PRLsection{Acknowledgments}
This work was supported by EPSRC under Grant No.~UKRI122
and by the Royal Society under Grant Nos.~
IES\textbackslash{}R2\textbackslash{}242309 and
RGS\textbackslash{}R2\textbackslash{}252194.  
\vspace{-7mm}
\bibliography{ref-list}
\appendix
 \section*{End Matter}
\label{app:highT}

\PRLsection{Long-range $R^{-3}$ scaling}%
To investigate the long-range behaviour of the susceptibility,
we consider the low-energy description around the $\Gamma$ point,
where the acoustic branches exhibit linear dispersions,
$\omega_{\mathbf q,\lambda}=v_\lambda|\mathbf q|$,
with $\lambda\in\{L,T\}$.
In the Cartesian basis, the acoustic eigenvectors are
\begin{equation}
\bm\epsilon^{\rm ac}_{\lambda}(\mathbf q)=
\begin{bmatrix}
\sqrt{M_A/M}\,\hat{\mathbf e}_\lambda(\mathbf q)\\[5pt]
\sqrt{M_B/M}\,\hat{\mathbf e}_\lambda(\mathbf q)
\end{bmatrix},
\end{equation}
where
$\hat{\mathbf e}_L=(\cos\theta,\sin\theta)^T$,
$\hat{\mathbf e}_T=(-\sin\theta,\cos\theta)^T$,
and $M=M_A+M_B$.
Introducing the mass weights $m_\alpha=\sqrt{M_\alpha/M}$,
the acoustic angular-momentum vertex on sublattice $\alpha$
takes the form
\begin{equation}
W^\alpha_{\lambda\lambda'}(\mathbf q+\mathbf k,\mathbf q)
=i m_\alpha^2
\begin{cases}
\sin\Delta\theta,&\lambda=\lambda',\\
\cos\Delta\theta,&\lambda, \lambda'=L,T,\\
-\cos\Delta\theta,&\lambda, \lambda'=T,L,
\end{cases}
\end{equation}
where
$\Delta\theta=\theta_{\mathbf q+\mathbf k}-\theta_{\mathbf q}$.
The corresponding vertex product,
$F_{\lambda\lambda'}^{\alpha\beta}
=W^\alpha_{\lambda\lambda'}W^{\beta *}_{\lambda\lambda'}$,
depends only on the relative momentum directions:
\begin{equation}
F_{\lambda\lambda'}^{\alpha\beta}
(\mathbf q,\mathbf q+\mathbf k)
=m_\alpha^2m_\beta^2
\begin{cases}
\sin^2\Delta\theta,&\lambda=\lambda',\\
\cos^2\Delta\theta,&\lambda\neq\lambda'.
\end{cases}
\end{equation}

At zero temperature, the kernel decomposes as
\begin{equation}
\mathcal K(x,y;0)
=\frac{(x-y)^2}{2xy(x+y)}
=\frac{1}{2x}+\frac{1}{2y}-\frac{2}{x+y},
\end{equation}
where $x=\hbar v_\lambda|\mathbf q|$ and
$y=\hbar v_{\lambda'}|\mathbf q+\mathbf k|$.
The first two terms yield only local contributions, since
\begin{align}
\sum_{\lambda\lambda'}\!F_{\lambda\lambda'}^{\alpha\beta}
\left(\frac{1}{x}+\frac{1}{y}\right)
&=\frac{m_\alpha^2m_\beta^2}{\hbar}
\left(\frac{1}{v_{\rm LA}}+\frac{1}{v_{\rm TA}}\right)\nonumber\\&\times
\left(\frac{1}{|\mathbf q|}+
\frac{1}{|\mathbf q+\mathbf k|}\right).
\end{align}
Both become momentum-independent upon integration in
the continuum limit, where the second follows from
$\mathbf q\to\mathbf q-\mathbf k$.
Thus, the leading nonanalytic contribution is governed
by the inverse-frequency-sum term,
\begin{equation}
\chi^{\rm ac}_{\alpha\beta}(\mathbf k)
\simeq
\sum_{\lambda,\lambda'}
\int_{|\mathbf q|<\Lambda}
\frac{d^2q}{A_{\rm BZ}}\,
\frac{g_\alpha g_\beta
F_{\lambda\lambda'}^{\alpha\beta}
(\mathbf q,\mathbf q+\mathbf k)
}{
\hbar v_\lambda|\mathbf q|
+\hbar v_{\lambda'}|\mathbf q+\mathbf k|
},
\end{equation}
up to momentum-independent and analytic contributions.
The denominator is homogeneous of degree one in momentum,
while the vertex product is invariant under simultaneous
rescaling of $\mathbf q$ and $\mathbf k$.
Subtracting the zero-momentum response and rescaling
$\mathbf q=|\mathbf k|\mathbf s$, with
$\hat{\mathbf k}=\mathbf k/|\mathbf k|$,
we obtain the leading nonanalytic term 
\begin{equation}
\Delta\chi^{\rm ac}_{\alpha\beta}(\mathbf k)
=\gamma_{\alpha\beta}|\mathbf k|.
\end{equation}

The coefficient can be evaluated analytically within
the equal-velocity approximation,
$v_{\rm LA}\simeq v_{\rm TA}\equiv
v=(v_{\rm LA}+v_{\rm TA})/2$.
Summing over the acoustic branches gives
\begin{equation}
\sum_{\lambda\lambda'}\!F_{\lambda\lambda'}^{\alpha\beta}
=2m_\alpha^2m_\beta^2
(\sin^2\!\Delta\theta+\cos^2\!\Delta\theta)
=2m_\alpha^2m_\beta^2.
\end{equation}
Retaining the zero-momentum subtraction and taking
$\Lambda\to\infty$, we find
\begin{align}
\gamma_{\alpha\beta}
&=
\frac{2g_\alpha g_\beta m_\alpha^2m_\beta^2}
{\hbar v A_{\rm BZ}}
\int d^2s
\left[
\frac{1}{|\mathbf s|+|\mathbf s+\hat{\mathbf k}|}
-\frac{1}{2|\mathbf s|}
\right]
\nonumber\\
&=
-\frac{\pi^2g_\alpha g_\beta m_\alpha^2m_\beta^2}
{4\hbar v A_{\rm BZ}}.
\end{align}
Using $A_{\rm BZ}=(2\pi)^2/A_{\rm cell}
=8\pi^2/(3\sqrt{3}a^2)$, we obtain
\begin{equation}
\gamma_{\alpha\beta}
=
-\frac{A_{\rm cell}g_\alpha g_\beta
m_\alpha^2m_\beta^2}{16\hbar v},
\end{equation}
recovering Eq.~\eqref{eq:Dchi} of the main text. 
The nonanalytic $|\mathbf k|$ dependence determines the
asymptotic real-space behaviour. Using
\begin{equation}
\int\frac{d^2k}{(2\pi)^2}
e^{i\mathbf k\cdot\mathbf R}|\mathbf k|
=-\frac{1}{2\pi R^3},
\qquad R>0,
\end{equation}
and the lattice-normalised Fourier transform, we obtain
\begin{equation}
J^{\rm ac}_{\alpha\beta}(R)
\simeq
\frac{A_{\rm cell}^2g_\alpha g_\beta
m_\alpha^2m_\beta^2}{32\pi\hbar vR^3}.
\end{equation}
The $R^{-3}$ decay originates from the nonanalyticity
of the acoustic response at the Brillouin-zone centre,
yielding an isotropic long-range contribution without
finite-wavevector oscillations.

In contrast, the optical--optical and acoustic--optical
channels do not contribute to this asymptotic tail
within the leading low-energy approximation.
Near the $\Gamma$ point, we approximate the degenerate
optical frequencies by $\omega_\lambda\simeq\omega_\Gamma$,
with polarization vectors
\begin{equation}
\bm\epsilon^{\rm op}_{\lambda}(\mathbf q)=
\begin{bmatrix}
\sqrt{M_B/M}\,\hat{\mathbf e}_\lambda(\mathbf q)\\[5pt]
-\sqrt{M_A/M}\,\hat{\mathbf e}_\lambda(\mathbf q)
\end{bmatrix}.
\end{equation}
For degenerate, dispersionless optical modes, the
optical--optical contribution vanishes because
$\mathcal K(x,x;0)=0$.
In the acoustic--optical channel, summing over the
degenerate optical polarizations removes the angular
dependence of the vertex product, leaving a response
that depends only on the acoustic momentum magnitude.
A shift of the integration variable then eliminates
the transferred-momentum dependence.
Thus, the optical channels contribute only local terms
within this approximation, while the acoustic--acoustic
channel governs the asymptotic $R^{-3}$ interaction.
Corrections beyond this approximation are subleading.

\PRLsection{Classical high-temperature limit}%
For $k_BT\gg\hbar\omega_{\mathbf q,\lambda}$ throughout
the Brillouin zone, the kernel reduces to
$\mathcal K(x,y;T)\simeq k_BT(x^{-2}+y^{-2})$.
Since each term depends on only one phonon frequency,
the sum over the other branch follows from completeness,
$\sum_\lambda\bm\epsilon_{\alpha,\lambda}(\mathbf q)
\bm\epsilon_{\beta,\lambda}^\dagger(\mathbf q)
=\delta_{\alpha\beta}I_{2\times2}$.
Using $\hat\sigma_y^2=I_{2\times2}$, we obtain
\begin{equation}
\sum_\lambda
W^\alpha_{\lambda\lambda'}W^{\beta*}_{\lambda\lambda'}
=\delta_{\alpha\beta}
\bm\epsilon_{\alpha,\lambda'}^\dagger(\mathbf q+\mathbf k)
\bm\epsilon_{\alpha,\lambda'}(\mathbf q+\mathbf k),
\end{equation}
where the vertex arguments are
$(\mathbf q+\mathbf k,\mathbf q)$.
The $x^{-2}$ term gives an analogous expression.
Shifting the integration variable in the $y^{-2}$
term eliminates the $\mathbf k$ dependence, yielding
\begin{equation}
\chi_{\alpha\beta}(\mathbf k)\simeq
-\delta_{\alpha\beta}g_\alpha^2 k_BT
\int_{\rm BZ}\frac{d^2q}{A_{\rm BZ}}
\sum_\lambda
\frac{|\bm\epsilon_{\alpha,\lambda}(\mathbf q)|^2}
{(\hbar\omega_{\mathbf q,\lambda})^2}.
\end{equation}
Thus, in the high-temperature limit, $\chi_{AB}(\mathbf k)=0$
and $\chi_{AA}(\mathbf k)$ becomes momentum-independent,
yielding $J_{AB}(R)=0$ and
$J_{AA}(R)\propto\delta_{\mathbf R,0}$.
The exchange between distinct sites therefore vanishes
in the classical limit, although thermal suppression of
the quantum $R^{-3}$ tail already sets in at
$R\sim\xi_T$ (Fig.~\ref{fig:3}).

\end{document}